\ifdefined\XeTeXversion
  \RequirePackage[OT1]{fontenc}
\fi
\documentclass[journal,onecolumn]{IEEEtran}
\usepackage{amsmath,amssymb,amsthm}

\usepackage{enumitem,booktabs,needspace}
\usepackage[hidelinks]{hyperref}
\hypersetup{pdftitle={Length Bounds and Structural Characterizations of Optimal (r, delta)-Locally Repairable Codes},
  pdfauthor={Kun Zhou and Meng Cao}}
\allowdisplaybreaks[1]
\setlist{topsep=4pt,itemsep=2pt,parsep=0pt}
\newcommand{\rank}{\operatorname{rank}}
\newcommand{\wt}{\operatorname{wt}}
\newcommand{\Row}{\operatorname{row}}
\newcommand{\supp}{\operatorname{supp}}
\theoremstyle{plain}
\newtheorem{thm}{Theorem}
\newtheorem{lem}{Lemma}
\newtheorem{prop}{Proposition}
\newtheorem{cor}{Corollary}
\theoremstyle{definition}
\newtheorem{defn}{Definition}
\newtheorem{example}{Example}

\begin{document}
\title{Length Bounds and Structural Characterizations
of Optimal $(r,\delta)$-Locally Repairable Codes}
\author{Kun Zhou and Meng Cao$^*$
\thanks{K. Zhou and M. Cao are with Beijing Institute of Mathematical Sciences and Applications, Beijing 101408, China (e-mail: kzhou@bimsa.cn and mengcaomath@126.com, respectively).}
\thanks{$^*$Corresponding author.}
\thanks{K. Zhou is supported by the National Natural Science Foundation of China under Grant No. 12401040. M. Cao is supported by the National Natural Science
Foundation of China under Grant No. 12401684.}}

\maketitle

\begin{abstract}
Classical $(r,\delta)$-Locally Repairable Codes(LRCs) have attracted considerable attention due to their efficiency in data storage. In this paper, we
investigate optimal $(r,\delta)$-LRCs and establish the
following results:

\begin{enumerate}
    \item For any fixed $r$, $\delta$, $q$, and $d$ with
    $d>2\delta$, the length of $q$-ary optimal
    $(r,\delta)$-LRCs is bounded, where $d$ denotes the
    minimum distance.

    \item An optimal $(r,\delta)$-LRC $\mathcal{C}$ satisfying
    $d(\mathcal{C})\leq 2\delta$ and Condition~(A) (see Section~\ref{sec:structure}) fall into
    exactly five classes. We characterize the form of the
    parity-check matrices for each class.

    \item Every code in (2) that is Euclidean
    or Hermitian dual-containing and satisfies
    $\lceil k/r\rceil\geq 4$ admits a minimal decomposition,
    where $k$ is the dimension.
\end{enumerate}

\end{abstract}


\section{Introduction}\label{sec:intro}
Locally recoverable codes (LRCs) were introduced to reduce
the repair cost in distributed storage systems.
Gopalan et al.~\cite{Gopalan2012} established a Singleton-like
bound for LRCs with locality $r$.
To enable local recovery from multiple erasures,
Prakash et al.~\cite{Prakash2012} introduced
$(r,\delta)$-locality and established the generalized
Singleton-like bound
\begin{equation}\label{eq:singleton-intro}
    d\leq n-k+1-
    \left(\left\lceil\frac{k}{r}\right\rceil-1\right)
    (\delta-1).
\end{equation}
An $(r,\delta)$-LRC attaining this bound is called
\emph{optimal}.

As with MDS codes, determining bounds on the lengths of optimal
$(r,\delta)$-LRCs over a fixed finite field is a fundamental
problem. For $\delta=2$, Luo et al.~\cite{Luo2019} constructed
optimal LRCs of unbounded length with $d=3,4$.
In contrast, Guruswami et al.~\cite{Guruswami2018} established
an upper bound of roughly $O(dq^3)$ for optimal LRCs with
$d\geq5$, and a tighter bound of $O(q^2)$ for $d=5$.
These results show that, for $\delta=2$, whether the code
length is bounded depends on whether $d>2\delta$,
naturally motivating the study of this phenomenon
for general $\delta$.

Fang and Fu~\cite{Fang2020} extended the cyclic code
constructions of Luo et al.~\cite{Luo2019} to general
$\delta$, obtaining several classes of optimal cyclic
$(r,\delta)$-LRCs of unbounded length.
Using a different approach based on parity-check matrices,
Kong et al.~\cite{Kong2021} further constructed optimal
$(r,\delta)$-LRCs of unbounded length with $d\leq2\delta$.
For $d>2\delta$, Cai et al.~\cite[Theorem~2]{Cai2020} obtained a
length bound under additional restrictions. Writing $k=ur+v$
with $0\leq v<r$, they assumed that $(r+\delta-1)\mid n$ and
that either $v=0$ or $u\geq 2(r+1-v)$.

Does the length remain bounded for fixed $q,r,\delta$, and
$d>2\delta$ when these restrictions are removed?
We answer this question affirmatively using a rank formula
that applies even when local protection sets overlap.

Another fundamental problem is the structural classification
of optimal $(r,\delta)$-LRCs.
The parity-check matrix approach has proven effective in addressing this problem over small finite fields. Using this approach, Hao et al.~\cite{Hao2020} determined
five classes of possible parameters for optimal binary
$(r,2)$-LRCs.
Subsequent studies~\cite{Hao2019,Hao2021,Xi2022,Xu2023}
extended this line of research to ternary and quaternary
codes, determining their possible parameters and providing
explicit constructions.

For $d\leq2\delta$ and $k>r$, we use this approach to classify
optimal $(r,\delta)$-LRCs over arbitrary finite fields under
Condition~(A) in \eqref{conditionA}. This condition requires an ordered
cover in which only consecutive local protection sets may
intersect and each set contributes a new coordinate.
For each class, we give an explicit form of the parity-check
matrix, necessary and sufficient conditions on its blocks,
and the code parameters whenever they can be determined.

Our first main result establishes a general length bound
for optimal $(r,\delta)$-LRCs with $d>2\delta$.

\begin{thm}\emph{(see also Theorem \ref{len-estimate})}
Let $\mathcal C$ be an optimal $[n,k,d]_q$ $(r,\delta)$-LRC with
$d>2\delta$. With $\delta_0=\lfloor\frac12\lfloor(d-1)/\delta\rfloor\rfloor$,
we have
\[
 n\leq(r+\delta-1)\frac{q^{d-\delta}-1}{q-1}+d-\delta.
\]
For fixed $r,\delta,d$, we have
$n=O(q^{(d-\delta)/\delta_0-1})$. More precisely, there exists a constant $c$ depending only on $r$, $\delta$, and $d$ such that
\[
    \limsup_{q\to\infty}
    \frac{n}{q^{(d-\delta)/\delta_0-1}}\leq c.
\]
\end{thm}

For $(d,\delta)=(5,2)$, this recovers the $O(q^2)$ bound of
Guruswami et al.~\cite{Guruswami2018}. Additional structure can
yield sharper bounds. For example, when $(r,\delta,d)=(2,3,8)$,
our bound gives $n=O(q^4)$. If the coordinates can be partitioned
into sets supporting $[4,2,3]_q$ local codes, the bound of
Chen et al.~\cite[Cor.~1(ii)]{Chen2022} gives
$n\leq 4\lfloor(q^2+q+1)/4\rfloor=O(q^2)$.
The following rank formula allows us to bound the length
without assuming such a partition.

\begin{thm}\emph{(see also Theorem \ref{rank-proof})}\label{lem-key1}
Let $\mathcal{C}$ be an optimal $(r,\delta)$-LRC with
parameters $[n,k,d]_q$.
Suppose that $t=\lceil k/r\rceil\geq2$ and that
$S_1,\ldots,S_t$ are local protection sets such that
$S_i\setminus\bigcup_{j<i}S_j\ne\varnothing$ for $2\leq i\leq t$.
Then, for every $i\in[t]$,
\[
 \rank \left(\bigcup_{j\in [t]\backslash \{i\}}S_j\right)<k,\qquad
 \rank \left(\bigcup_{j=1}^t S_j\right)=k.
\]
\end{thm}

Our second main result classifies optimal $(r,\delta)$-LRCs
with $d\leq2\delta$ satisfying Condition~(A) in \eqref{conditionA} in terms of
their parity-check matrices.
Since optimal $(r,\delta)$-LRCs admitting a minimal decomposition
have already been characterized in Theorem~\ref{adjacent},
their parity-check matrix forms are omitted below.

\begin{thm}\emph{(see also Theorem \ref{main-thm-x1})}
Let $\mathcal C$ be an optimal $[n,k,d]_q$ $(r,\delta)$-LRC with
$k>r$ and $d\leq2\delta$ satisfying Condition~(A). Set $t=\lceil k/r\rceil$. Then, $\mathcal C$ belongs to one of the following five cases:
\begin{enumerate}[label=(\arabic*)]
 \item If $d<2\delta$, then $\mathcal C$ admits a minimal decomposition.
 \item If $d=2\delta$ and $r=1$, then $\mathcal C$ has parameters
 $[(t+1)\delta,t,2\delta]_q$ and a parity-check matrix of the form
 \eqref{pari-form3}.
 \item If $d=2\delta$ and $r>1$, the following cases arise.
 \begin{enumerate}[label=(3.\arabic*)]
 \item If $t=2$, then $\mathcal C$ admits a minimal decomposition
 or has a parity-check matrix of the form \eqref{pari-form2-x1}. In the latter case, it has parameters $[r+3\delta-1,r+1,2\delta]_q$.
 \item If $t=3$, then $\mathcal C$ admits a minimal decomposition
 or has a parity-check matrix of the form \eqref{pari-form2-y1}. In the latter case, it has parameters $[2r+4\delta-2,2r+1,2\delta]_q$.
 \item If $t\geq4$, then $\mathcal C$ admits a minimal decomposition.
 \end{enumerate}
\end{enumerate}
Conversely, if a code belongs to one of these five classes, then it is an optimal $(r,\delta)$-LRC with minimum distance $d\leq 2\delta$ satisfying Condition~(A) in \eqref{conditionA}.
\end{thm}

As an application of this classification to quantum
$(r,\delta)$-LRCs, we establish the following result.

\begin{thm}\emph{(see also Theorem \ref{main-thm-quantum})}
Let $\mathcal{C}$ be an optimal Euclidean (resp.\ Hermitian)
dual-containing $(r,\delta)$-LRC with parameters $[n,k,d]_q$
and $d\leq2\delta$. Set $t=\lceil k/r\rceil$. Then:
\begin{itemize}
    \item[(i)] $\mathcal{C}$ admits a minimal decomposition
    if $\mathcal{C}$ satisfies Condition (A) in \eqref{conditionA} and $t\geq4$.
    \item[(ii)] If $C$ in \eqref{setC} is a union of pairwise
    disjoint local protection sets, then $\mathcal{C}$
    admits a minimal decomposition. Moreover, for $d<2\delta$,
    the induced quantum $(r,\delta)$-LRC is impure if and
    only if $n=t(d+\delta-2)$ and $t\geq 3$.
\end{itemize}
\end{thm}

The remainder of this paper is organized as follows.
Section~II presents the preliminaries.
Section~III establishes a general length bound for optimal
$(r,\delta)$-LRCs with $d>2\delta$ and derives new rank
formulas for local protection sets.
Section~IV classifies optimal $(r,\delta)$-LRCs with
$d\leq2\delta$ satisfying Condition~(A) in \eqref{conditionA} in terms of their
parity-check matrices. Section~\ref{sec:quantum} presents an application to
quantum $(r,\delta)$-LRCs.

\section{Preliminaries}\label{sec:prelim}
\subsection{Notation and terminology}
\begin{itemize}
\item For a set $S$, let $|S|$ denote its cardinality.

\item For a positive number $m$, let $[m]$ denote the set $\{1,\ldots, m\}$.

\item For a subset $S$ of a vector space $V$, let $\rank(S)$ denote the dimension of the subspace spanned by $S$.

\item For an $(r, \delta)$-LRC with parameters $[n,k,d]_q$, we write $t=\lceil k/r\rceil$ and $L=r+\delta-1$ for simplicity. We assume that $t\geq 2$ unless otherwise stated.
\end{itemize}
\subsection{Linear codes}
A {\it linear code} over $\mathbb{F}_{q}$ of length $n$, dimension $k$ and minimum (Hamming) distance $d$ is denoted by $[n,k,d]_{q}$. Such a code forms a $k$-dimensional subspace of the vector space $\mathbb{F}_{q}^{n}$. By the {\it Singleton bound}, the minimum distance satisfies $d\leq n-k+1$. When equality $d=n-k+1$ holds, the code is called a {\it maximum distance separable (MDS) code}.

For a linear code $\mathcal{C}$ of length $n$ over $\mathbb{F}_{q}$ (resp. $\mathbb{F}_{q^{2}}$), its {\it Euclidean dual} $\mathcal{C}^{\perp_{\mathrm{E}}}$ (resp. {\it Hermitian dual} $\mathcal{C}^{\perp_{\mathrm{H}}}$) is defined by
\begin{align*}
\mathcal{C}^{\perp_{\mathrm{E}}}=\Big\{\mathbf{x}=(x_{1},\ldots,x_{n})\in\mathbb{F}_{q}^{n}:\
\langle\mathbf{x},\mathbf{y}\rangle=\sum_{i=1}^n x_i y_i=0 \ \mathrm{for} \ \mathrm{all} \  \mathbf{y}=
(y_{1},\ldots,y_{n})\in \mathcal{C}\Big\}
\end{align*}
and
\begin{align*}
\mathcal{C}^{\perp_{\mathrm{H}}}=\Big\{\mathbf{x}=(x_{1},\ldots,x_{n})\in\mathbb{F}_{q^{2}}^{n}:\
\langle\mathbf{x},\mathbf{y}\rangle_{\mathrm{H}}=\sum_{i=1}^n x_i y_i^{q}=0 \ \mathrm{for} \ \mathrm{all} \  \mathbf{y}=
(y_{1},\ldots,y_{n})\in \mathcal{C}\Big\}.
\end{align*}
If $\mathcal{C}\subseteq\mathcal{C}^{\perp_{\mathrm{E}}}$ (resp. $\mathcal{C}\subseteq\mathcal{C}^{\perp_{\mathrm{H}}}$), then $\mathcal{C}$ is called {\it Euclidean self-orthogonal}
(resp. {\it Hermitian self-orthogonal}).
Conversely, if $\mathcal{C}^{\perp_{\mathrm{E}}}\subseteq\mathcal{C}$ (resp. $\mathcal{C}^{\perp_{\mathrm{H}}}\subseteq\mathcal{C}$), then $\mathcal{C}$ is called
{\it Euclidean dual-containing} (resp. {\it Hermitian dual-containing}).

\subsection{Quantum codes}
Denote by $[\mspace{-2mu}[n,k,d]\mspace{-2mu}]_{q}$ a $q$-ary quantum code of length $n$, dimension $q^{k}$, and minimum distance $d$. Such a code is a $q^{k}$-dimensional subspace of the $q^{n}$-dimensional complex Hilbert space $(\mathbb{C}^{q})^{\otimes n} \cong \mathbb{C}^{q^{n}}$. It is capable of detecting up to $d-1$ quantum errors and correcting up to $\left\lfloor \frac{d-1}{2} \right\rfloor$ quantum errors. The minimum distance $d$ of an $[\mspace{-2mu}[n,k,d]\mspace{-2mu}]_{q}$ quantum code is constrained by the \emph{quantum Singleton bound}, which states that $2d \leq n-k+2$. A quantum code meeting this bound with equality, i.e., $2d = n - k + 2$, is referred to as a \emph{quantum MDS code}.
For further background on quantum codes, we refer the reader to \cite{Ashikhmin2001Nonbinary,Calderbank1998Quantum,Ketkar2006Nonbinary,Knill1997Theory,Gottesman1997Stabilizer,Grassl2004On,Rains1999Nonbinary}.

The CSS construction, named after Calderbank and Shor \cite{Calderbank1996Good} and Steane \cite{Steane1996Simple}, provides an efficient method for obtaining quantum codes from a pair of linear codes.

\begin{prop}{\rm (\!\!\cite{Calderbank1996Good,Steane1996Simple}, CSS Construction)} \label{css}
Let $\mathcal{C}_{i}$ be an $[n,k_{i},d_{i}]_{q}$ linear code for $i=1,2$ such that $\mathcal{C}_{2}^{\bot_{\mathrm{E}}}\subseteq\mathcal{C}_{1}$.
Then there exists an $[\mspace{-2mu}[n,k_{1}+k_{2}-n,d]\mspace{-2mu}]_{q}$ quantum code, where
\begin{align}\label{distanceee}
d&=\begin{cases}
\mathrm{min}\{d_1,d_2\}, & \mathrm{if}\ \mathcal{C}_{2}^{\bot_{\mathrm{E}}}=\mathcal{C}_{1},\\
\mathrm{min}\{\mathrm{wt}(\mathcal{C}_{1}\backslash\mathcal{C}_{2}^{\bot_{\mathrm{E}}}),\mathrm{wt}(\mathcal{C}_{2}\backslash\mathcal{C}_{1}^{\bot_{\mathrm{E}}})\}, & \mathrm{if}\ \mathcal{C}_{2}^{\bot_{\mathrm{E}}}\neq\mathcal{C}_{1}.
\end{cases}
\end{align}
\end{prop}

The following proposition, known as the Hermitian construction, offers an effective method for producing a quantum code from a Hermitian dual-containing code.

\begin{prop}{\rm (\!\!\cite{Ashikhmin2001Nonbinary}, Hermitian construction)}\label{proposition6}
Let $\mathcal{C}$ be an $[n,k,d]_{q^{2}}$ Hermitian dual-containing code. Then there exists an $[\mspace{-2mu}[n,2k-n,\geq d]\mspace{-2mu}]_{q}$ quantum code.
\end{prop}

\subsection{Optimal \texorpdfstring{$(r,\delta)$}{(r, delta)}-LRCs}\label{LRC}
Let $\mathcal{C}$ be an $[n,k,d]_q$ linear code with a generator matrix
$G$, expressed in column vector form as $G=(\mathbf{c}_1,\ldots,\mathbf{c}_n)$. Recall the following set:
\begin{align}
C=\{(1,\mathbf{c}_1),\ldots,(n,\mathbf{c}_n)\}\subseteq [n]\times \mathbb{F}_{q}^k, \label{setC}
\end{align}
which is used to determine the generator matrix $G$. For any coordinate subset $S=\{j_1,\ldots,j_i\}\subseteq [n]$, the punctured code $\mathcal{C}|_S$ is obtained by restricting $G$ to columns indexed by $S$, which gives the generator matrix $G_{S}=(\mathbf{c}_{j_1},\ldots,\mathbf{c}_{j_i})$ for $\mathcal{C}|_S$. For convenience, we use the following notation
$$\rank(S):=\rank(\{\mathbf{c}_{j_1},\ldots,\mathbf{c}_{j_i}\}).$$

For an $[n, k, d]_q$ linear code $\mathcal{C}$, the $i$th symbol $c_i$, where $i\in[n]$,
of $\mathcal{C}$ is said to have {\it $(r, \delta)$-locality} if there exists a subset $S_i$ $\subseteq [n]$ containing $i$ and a punctured code
$\mathcal{C}|_{S_i}$ such that the length $|S_i| \leq r + \delta -1$ and the minimum distance $d(\mathcal{C}|_{S_i})\geq \delta $. The set $S_i$ is called a \emph{local protection set} and the code $\mathcal C|_S$ is called the corresponding \emph{local protection code}. The code $\mathcal{C}$ is called an {\it $(r, \delta)$-LRC} if every symbol has $(r,\delta)$-locality.

For an $(r, \delta)$-LRC with parameters $[n,k,d]_q$, recall the following notation:
\begin{equation}\label{basic-identities}
 t=\lceil k/r\rceil,\qquad L=r+\delta-1.
\end{equation}
The {\it generalized Singleton-like bound} for $(r,\delta)$-LRCs, as established in \cite{Prakash2012}, imposes the following fundamental constraint on code parameters:
\begin{equation}\label{eq:singleton-lrc}
d\leq n-k+1-(t-1)(\delta-1).
\end{equation}
Codes attaining equality in this bound are called {\it optimal $(r, \delta)$-LRCs}. For an optimal $(r, \delta)$-LRC with parameters $[n,k,d]_q$, the equation \eqref{eq:singleton-lrc} gives
\begin{equation}\label{redundancy}
 n-k=t(\delta-1)+d-\delta.
\end{equation}

For a code $\mathcal{C}$ with parameters $[n,k,d]_q$, recall the set $C$ given in \eqref{setC}. The following identity is well known (see, e.g., \cite{MacWilliams1917}):
\begin{equation}\label{rank-distance}
 n-d=\max\{|U|:U\subseteq C \text{ such that }\rank(U)<k\}.
\end{equation}
Indeed, puncturing shows that $\rank(U)=k$ if $|U|> n-d$. Moreover, there exists some $U_0$ such that $\rank(U_0)<k$ and $|U_0|=n-d$. Hence, the above equation holds.

\begin{lem}\label{lem-step}
Let $\mathcal{C}$ be an $(r,\delta)$-LRC and let $S$ be a local protection set. Recall the set $C$ in \eqref{setC} and let $U\subseteq C$. If
$h=\rank(U\cup S)-\rank(U)>0$, then
\begin{equation}\label{ineq-te1}
 h\leq |S\setminus U|-(\delta-1),\qquad h\leq r.
\end{equation}
\end{lem}
\begin{proof}
Let $T\subseteq S$ be any subset such that $|T|\leq \delta-1$. Since $d(\mathcal{C}|_S)\geq \delta$ and the equation \eqref{rank-distance} holds, the columns of $G_{S\setminus T}$ span those of $G_S$. From this, we know that if $|S\setminus U|\leq \delta-1$, then $h=0$ which contradicts the assumption. Hence $|S\setminus U|\geq\delta$. Choose any $V\subseteq S\setminus U$ of size $\delta-1$ and let $V^c=S\backslash V$. From the previous discussion, we obtain $\rank(U\cup V^c)=\rank(U\cup S)$, which implies $h\leq |S\setminus U|-(\delta-1)$. Combining this with $|S|\leq r+\delta-1$, we obtain $h\leq r$.
\end{proof}

Recall the following result from \cite[Theorem 3.9]{ZhouCao2025-Opt}.
\begin{thm}\label{mdsp}
Every local protection code of an optimal \((r,\delta)\)-LRC is an MDS code with parameters of the form \([l \le r+\delta-1, l+1-\delta, \delta]_q\).
\end{thm}

We also need the following corollary from \cite[Corollary 3.13]{ZhouCao2025-Opt}.
\begin{cor}\emph{(Mutual Rigidity Constraints)}\label{rigidity}
Let $\mathcal{C}$ be an optimal $(r,\delta)$-LRC with parameters $[n,k,d]_{q}$. Suppose $\{S_i:\;i\in [m]\}$ are local protection sets. Let $U_i=\cup_{j=1}^i S_j$ for $i\in [m]$. Suppose that $\{U_i\}_{i\in [m]}$ satisfy the following conditions:
\begin{itemize}
\item [(1)] $\rank(U_m)<k$;

\item [(2)]
$\rank(U_{i})-\rank(U_{i-1})\geq 1$ for all $i\in [m]\backslash \{1\}$.
\end{itemize}
Then, for all $i\in [m-1]$, the following rank-cardinality relation holds:
\begin{align}\label{rig}
\rank(U_{i+1})-\rank(U_i)=|U_{i+1}|-|U_i|-(\delta-1).
\end{align}
\end{cor}

\subsection{Optimal Quantum \texorpdfstring{$(r, \delta)$}{(r, delta)}-LRCs}

In the pioneering work of Galindo et al.~\cite{Galindo2024}, the authors established a connection between classical codes with the Hermitian dual-containing
(resp. Euclidean dual-containing) property and quantum $(r, \delta)$-LRCs. Building upon this result, they further investigated optimal pure quantum $(r, \delta)$-LRCs constructed from classical codes and introduced the following definition.

\begin{defn}{\rm (\!\!\cite[Definition 33]{Galindo2024})}\label{quan-LRC}
Let $\mathcal{C}\subseteq \mathbb{F}_{q^2}^n$ (resp. $\mathcal{C}\subseteq \mathbb{F}_{q}^n$) be a linear code. Suppose $\mathcal{C}$ is Hermitian dual-containing (resp. Euclidean dual-containing), $\dim(\mathcal{C})=\frac{n+k}{2}$ and $\mathcal{C}$ is an $(r, \delta)$-LRC. If $\mathcal{C}$ is pure and if the induced quantum code with parameters $[\mspace{-2mu}[n,k,d(\mathcal{C})]\mspace{-2mu}]_{q}$ satisfies
\begin{align}
k + 2d(\mathcal{C}) + 2(\lceil \frac{n+k}{2r}\rceil -1)(\delta-1)=n+2,\label{quan-inqu}
\end{align}
then the induced quantum code with parameters $[\mspace{-2mu}[n,k, d(\mathcal{C})]\mspace{-2mu}]_{q}$ is said to be an \it optimal pure quantum $(r, \delta)$-LRC.
\end{defn}

\section{The Length Bound for \texorpdfstring{$d>2\delta$}{d > 2 delta}}\label{sec:length}
To give a length bound for an optimal $(r,\delta)$-LRC with minimum distance $d>2\delta$, we derive rank formulas for local protection sets that are essential for proving Theorem \ref{thm-class1}.

\subsection{Proof of the rank formula and its consequence}
A coordinate is \emph{private} to $S_i$ in a given family of local protection sets $\{S_j\}_{j\in [m]}$ if
it belongs to $S_i$ and no other member of that family.
The family need not cover $[n]$. The following consequence of
Theorem~\ref{lem-key1} is valid for every optimal $(r,\delta)$-LRC.

\begin{thm}\label{rank-proof}
Under the hypotheses of Theorem~\ref{lem-key1}, the conclusions of Theorem~\ref{lem-key1} hold, as does the following statement:
\begin{equation}\label{private}
 P_i=S_i\setminus\bigcup_{j\ne i} S_j,\qquad |P_i|\geq\delta
 \quad (i\in [t]).
\end{equation}
\end{thm}
\begin{proof}
By Lemma \ref{lem-step}, we obtain
\[
 \rank\left(\bigcup_{j\ne i}S_j\right)
 \leq\sum_{j\ne i}\rank(S_j)\leq(t-1)r<k.
\]

By all-symbol locality, there exist local protection sets
$S_{t+1},\ldots,S_{t+u}$ with $[n]=\bigcup_{j\in [t+u]}S_j$.
Let $U_i=\bigcup_{j=1}^i S_j$ for $i\in [t+u]$ and let $U_0=\varnothing$. Then we have $U_{t+u}=[n]$ by definition. Let
\[
 \ell=\min\{j\in[t+n]:\rank(U_j)=k\},\qquad
 a_j=|C_j\setminus U_{j-1}|,\qquad
 h_j=\rank(U_j)-\rank(U_{j-1}).
\]
Set $J=\{j:1\leq j<\ell,\ h_j>0\}$. Since $h_j\leq r$, we obtain $k=\sum_{j=1}^{\ell}h_j\leq(|J|+1)r$ which implies
\[
|J|\geq t-1.
\]
Since $\rank(U_{\ell-1})<k$, a basis extension gives
$U_{\ell-1}\subseteq B\subseteq[n]$ with
\[
 \rank(B)=k-1,\qquad
 |B|-(k-1)=|U_{\ell-1}|-\rank(U_{\ell-1}),
\]
where the last equation follows from the minimal addition in the basis extension.  The equation \eqref{rank-distance} implies $|B|\leq n-d$.
By optimality of $\mathcal{C}$,
\[
\begin{aligned}
 (t-1)(\delta-1)
 &=n-d-k+1\\
 &\geq |B|-(k-1)\\
 &=|U_{\ell-1}|-\rank(U_{\ell-1})\\
 &=\sum_{j=1}^{\ell-1}(a_j-h_j)\\
 &\geq |J|(\delta-1)+\sum_{\substack{1\leq j<\ell\\j\notin J}} a_j
 \geq(t-1)(\delta-1),
\end{aligned}
\]
where the last inequality follows from Lemma \ref{lem-step}. Combining this with $|J|\geq t-1$, we have
\[
 J=\{j:1\leq j<\ell,\ a_j>0\},\qquad |J|=t-1.
\]
Since $a_j>0$ for all $j\in[t]$, the inequality $\ell>t$
would imply $[t]\subseteq J$, a contradiction.
Hence $\ell\leq t$ which implies $\rank(U_t)=k$.

For each $i$ take $U=\bigcup_{j\ne i}S_j$ and add $S_i$ last.
Lemma~\ref{lem-step} now gives
$1\leq k-\rank(U)\leq |S_i|-(\delta-1)$, proving \eqref{private}.
\end{proof}

The two-set case gives the following result, which we use repeatedly in the proof of Theorem~\ref{main-thm-x1}.

\begin{cor}\label{coro-key1}
If $t\geq2$ and $S,T$ are distinct local protection sets of an
optimal LRC, then $|S\setminus T|\geq\delta$ and
$|T\setminus S|\geq\delta$.
\end{cor}
\begin{proof}
We first claim that $S \not\subseteq T$. Otherwise, we have $S\subsetneq T$. By Theorem~\ref{mdsp},
$\mathcal C|_T$ (resp. $\mathcal C|_S$) is MDS with parameters $[|T|,k_T,\delta]$ (resp. $[|S|,k_S,\delta]$), where $k_T$(resp. $k_S$) is the dimension. Since $k_T=\dim(\mathcal C|_T)\geq \dim(\mathcal C|_S)=k_S$ and $|S|<|T|$, we obtain $d(\mathcal C|_T)>d(\mathcal C|_S)$, contradicting $d(\mathcal C|_T)=d(\mathcal C|_S)=\delta$. Hence, $S \not\subseteq T$. Similarly, we have $T \not\subseteq S$.

As in the proof of Theorem \ref{rank-proof}, we can find a family of local protection sets $\{S_i\}_{i=1}^t$ with $S_1=S, S_2=T$ satisfying $\rank(\bigcup_{j\in [t]}S_j)=k$ and $S_i\setminus\bigcup_{j<i}S_j\ne\varnothing$ for $2\leq i\leq t$. Applying Theorem \ref{rank-proof}, we obtain $|P_i|\geq\delta$ where $P_i=S_i\setminus\bigcup_{j\ne i} S_j$. This implies $|T\setminus S|\geq\delta$. Similarly, we have $|S\setminus T|\geq\delta$.
\end{proof}

\subsection{An inequality for optimal \texorpdfstring{$(r,\delta)$}{(r, delta)}-LRCs with minimum distance \texorpdfstring{$d>2\delta$}{d > 2 delta}}
Theorem \ref{rank-proof} yields the following length bound. In the following theorem, we also include the case $t=1$.
\begin{thm}\label{thm-class1}
Let $\mathcal C$ be an optimal $(r,\delta)$-LRC with parameters $[n,k,d]_q$
such that $d>2\delta$. For $b=\lfloor(d-1)/\delta\rfloor$ and
$a=\lfloor b/2\rfloor$, we have
\begin{equation}\label{len-inequ}
 \sum_{j=0}^{a}\binom tj(q-1)^j\leq q^{d-\delta},
 \qquad t\leq\frac{q^{d-\delta}-1}{q-1},
\end{equation}
where $\binom uj=0$ for $j>u$.
\end{thm}
\begin{proof}
Since $b\geq2$, we have $a\geq1$. If $t=1$, the sum is
$1+(q-1)=q< q^{d-\delta}$, so both assertions hold. Assume $t\geq2$.

\emph{Step 1. }
As in the proof of Theorem \ref{rank-proof}, we can always find local protection sets $\{S_i\}_{i\in [t]}$ satisfying $S_i\setminus\bigcup_{j<i}S_j\ne\varnothing$ for $2\leq i\leq t$. Let $P_i=S_i\setminus\bigcup_{j\ne i} S_j$ and set $p_i=|P_i|$ for $i\in [t]$. By Theorem~\ref{rank-proof}, we have
$p_i\geq\delta$. For each $S_i$, choose a parity-check matrix of $\mathcal{C}|_{S_i}$ denoted by $H_i$, and denote its zero extension to $[n]$ by $\widetilde{H_i}$. It has $\delta-1$ rows belonging
to $\mathcal C^{\perp_{\rm E}}$ by definition.

Since $p_i\geq \delta$, we can write $P_i=I_i\sqcup J_i$ with $|I_i|=\delta-1$ and
$|J_i|=p_i-(\delta-1)\geq1$. Consider the restriction of $H_i$ to the columns indexed by $I_i$, denoted by $H_{I_i}$, i.e., the submatrix of $H_i$ consisting of columns indexed by $I_i$. By Theorem \ref{mdsp}, $\mathcal{C}|_{S_i}$ is an MDS code, which implies that the matrix $H_{I_i}$ is invertible. Extending the rows of the matrices $\{\widetilde{H_i}\}_{i\in [t]}$ to a basis of $\mathcal C^{\perp_{\rm E}}$, we may assume, after permuting the columns, that \(\mathcal{C}\) has a parity-check matrix of the form
\begin{align}
H=\begin{pmatrix}
\widetilde{H_1}\\
\vdots\\
\widetilde{H_t}\\
B
\end{pmatrix}. \label{pari-uni3}
\end{align}
Since $p_i\geq\delta$ and $\mathcal{C}|_{S_i}$ is an MDS code, the first $t(\delta-1)$ rows have rank $t(\delta-1)$. Combining this with \eqref{redundancy}, we see that the matrix $B$ has exactly $g=d-\delta$ rows.
Let $P=\bigcup_{i\in [t]} P_i$. Using $P_i=I_i\sqcup J_i$, we may assume that the restriction of the resulting matrix to $P$ is
\begin{equation}\label{private-H}
 H_P=\left(\begin{array}{cc|cc|c|cc}
 D_1&F_1&0&0&\cdots&0&0\\
 0&0&D_2&F_2&\cdots&0&0\\
 \multicolumn{2}{c|}{\vdots}&\multicolumn{2}{c|}{\vdots}&\ddots&
 \multicolumn{2}{c}{\vdots}\\
 0&0&0&0&\cdots&D_t&F_t\\ \hline
 X_1&Y_1&X_2&Y_2&\cdots&X_t&Y_t
 \end{array}\right).
\end{equation}
Here $D_i=H_{I_i}$ is an invertible $(\delta-1)\times (\delta-1)$ matrix, $F_i$ has $p_i-\delta+1$ columns, and $(X_i,Y_i)$ is the restriction of $B$ to the columns indexed by $P_i$ across all $g$ rows.

\emph{Step 2.}
Let $R_i=D_i^{-1}F_i$ and set
\begin{equation}\label{extracted}
 W_i=Y_i-X_iR_i,\qquad W=(W_1\mid\cdots\mid W_t),\qquad
 N=\sum_{i=1}^t(p_i-s)\geq t .
\end{equation}
A direct calculation gives
\[
 \begin{pmatrix}F_i\\Y_i\end{pmatrix}
 -\begin{pmatrix}D_i\\X_i\end{pmatrix}R_i
 =\begin{pmatrix}O\\W_i\end{pmatrix},
\]
where $O$ is the zero matrix. Define the extracted code
$\widetilde{\mathcal C}=\{z\in\mathbb F_q^N:Wz^T=0\}$. Its
dimension satisfies
\begin{equation}\label{dim1}
 \widetilde k=N-\rank W\geq N-g.
\end{equation}

\emph{Step 3.}
Let $s=\delta-1$ for convenience. For $\mathbf{z}=(\mathbf{z}_1,\ldots,\mathbf{z}_t)\in\widetilde{\mathcal C}$ with
$\mathbf{z}_i\in\mathbb F_q^{p_i-s}$, define $\mathbf{x}\in \mathbb{F}_q^n$ by
\begin{equation}\label{lift}
 \mathbf{x}_{I_i}^T=-R_i \mathbf{z}_i^T,\qquad \mathbf{x}_{J_i}=\mathbf{z}_i,\qquad \mathbf{x}_{P^c}=\mathbf{0},
\end{equation}
where $\mathbf{0}$ is the zero vector indexed by $P^c$. Since $(-D_iR_i+F_i)\mathbf{z}_i^T=0$ and $\sum_i(Y_i-X_iR_i)\mathbf{z}_i^T=W\mathbf{z}^T=0$, we obtain $\mathbf{x}\in\mathcal C$, and $\mathbf{x}\ne0$ if $\mathbf{z}\ne0$ because the
entries on $J_i$ reproduce $\mathbf{z}$. Let $\wt(\mathbf{z})=u$. Then we have
\[
 \wt(\mathbf{x})\leq u+s\,|\{i:z_i\ne0\}|\leq (s+1)u=\delta u.
\]
If $1\leq u\leq b$, then $\wt(\mathbf{x})=\delta u\leq b\delta\leq d-1$, contradicting $d\leq\wt(\mathbf{x})$. Thus every nonzero word of $\widetilde{\mathcal C}$ has weight at least $b+1$.

\emph{Step 4.}
If $\widetilde k>0$, then
$\widetilde d=d(\widetilde{\mathcal C})\geq b+1\geq2a+1$.
The $q$-ary Hamming bound for the code $\widetilde{\mathcal C}$ with parameters
$[N,\widetilde k,\widetilde d]_q$ at radius $a$ gives
\begin{equation}\label{bound1}
 q^{\widetilde k}\sum_{j=0}^a\binom Nj(q-1)^j\leq q^N.
\end{equation}
If $\widetilde k=0$, there is only one codeword, so its single
Hamming ball also satisfies \eqref{bound1}. Using $N\geq t$ and \eqref{dim1}, we obtain
\begin{equation}\label{bound5}
 \sum_{j=0}^a\binom tj(q-1)^j
 \leq\sum_{j=0}^a\binom Nj(q-1)^j
 \leq q^{N-\widetilde k}=q^{\rank W}\leq q^{d-\delta}.
\end{equation}
Considering the first two terms of this inequality, we obtain $1+t(q-1)\leq q^{d-\delta}$, as required.
\end{proof}

\subsection{Proof of the length bound}
The inequalities \eqref{len-inequ} give a length
bound for every optimal $(r,\delta)$-LRC with minimum distance $d>2\delta$.

\begin{cor}\label{length-explicit}
Under the assumptions of Theorem~\ref{thm-class1}, with $g=d-\delta$, we have
\begin{align}
 n&\leq L\frac{q^g-1}{q-1}+g,\label{len-explicit}\\
 n&\leq L\left(a-1+
       \left(\frac{a!\,q^g}{(q-1)^a}\right)^{1/a}\right)+g .
 \label{len-strong}
\end{align}
\end{cor}
\begin{proof}
By \eqref{redundancy}, $n=k+t(\delta-1)+g\leq tL+g$. The second
inequality in \eqref{len-inequ} gives \eqref{len-explicit}.
If $t\geq a$, the degree $a$ term in the first inequality of \eqref{len-inequ} gives
\[
 \frac{(t-a+1)^a}{a!}(q-1)^a
 \leq \binom ta(q-1)^a\leq q^g .
\]
Solving for $t$ gives \eqref{len-strong}, which also holds for
$t<a$ since then $t\leq a-1$. Hence, $n=O(q^{g/a-1})$ with the constant depending
only on $r,\delta,d$.
\end{proof}
We can now prove the following theorem.
\begin{thm}\label{len-estimate}
Let $\mathcal C$ be an optimal $[n,k,d]_q$ $(r,\delta)$-LRC with
$d>2\delta$. With $\delta_0=\lfloor\frac12\lfloor(d-1)/\delta\rfloor\rfloor$,
we have
\[
 n\leq(r+\delta-1)\frac{q^{d-\delta}-1}{q-1}+d-\delta.
\]
For fixed $r,\delta,d$, we have
$n=O(q^{(d-\delta)/\delta_0-1})$. More precisely, there exists a constant $c$ depending only on $r$, $\delta$, and $d$ such that
\[
    \limsup_{q\to\infty}
    \frac{n}{q^{(d-\delta)/\delta_0-1}}\leq c.
\]
\end{thm}
\begin{proof}
The result follows from equations \eqref{len-explicit}, \eqref{len-strong}.
\end{proof}
In particular, the case $(d,\delta)=(5,2)$ gives $O(q^2)$ as in \cite{Guruswami2018}.

\section{The Five Cases for optimal \texorpdfstring{$(r,\delta)$}{(r, delta)}-LRCs satisfying Condition A with \texorpdfstring{$d\leq 2\delta$}{d <= 2 delta}}\label{sec:structure}
The families of arbitrarily long optimal $(r,\delta)$-LRCs
constructed by Kong et al.~\cite{Kong2021} have disjoint local
protection sets. For $d\leq2\delta$, we use Theorem~\ref{rank-proof}
to study how the structure of optimal codes changes when
consecutive sets may overlap.

\begin{defn}\label{mini-dec}
An $(r,\delta)$-LRC satisfies \emph{Condition~(A)} if it has an
ordered cover by local protection sets $S_1,\ldots,S_m$ with
\begin{equation}\label{conditionA}
 \begin{gathered}
 \relax[n]=\bigcup_{i=1}^m S_i,\qquad
 S_i\cap S_j=\varnothing\quad (|i-j|>1),\\
 S_i\setminus\bigcup_{j<i}S_j\ne\varnothing
                   \qquad (2\leq i\leq m),
 \end{gathered}
\end{equation}
where $n$ is the length of the code. Such a cover with $m=t$ is called a \emph{minimal decomposition}
\cite{ZhouCao2025-Opt}.
\end{defn}

Every disjoint cover satisfies Condition~(A) in any order.
The condition also accommodates unavoidable overlaps.
In Example~\ref{ex-min1}, the first two parity checks cover all
seven coordinates and share only coordinate~$4$. The dual distance
is four, so every local protection set has size at least four,
ruling out a disjoint cover.

Optimality alone does not imply Condition~(A). Consider the binary
$[7,3,4]$ simplex code, an optimal $(2,2)$-LRC~\cite{Hao2020}.
Its generator columns are the seven nonzero vectors of $\mathbb F_2^3$,
so its local protection sets are precisely the lines $\{x,y,x+y\}$
of the Fano plane. Any two lines meet, yet at least three are
needed to cover all seven points.

\subsection{Counting the number of local protection sets}
Under Condition~(A), $S_i$ can meet the preceding union only in
$S_{i-1}$ for $i\geq2$. Corollary~\ref{coro-key1} therefore guarantees
at least $\delta$ new coordinates at each step, which bounds $m$.

\begin{lem}\label{lem-2de}
For an optimal $(r,\delta)$-LRC and a cover of local protection sets satisfying Condition~(A) in \eqref{conditionA}, we have
\begin{equation}\label{cover-bound}
 t\leq m\leq t+\left\lfloor\frac d\delta\right\rfloor-1.
\end{equation}
Consequently $m=t$ for $d<2\delta$, and $m\in\{t,t+1\}$ for
$d=2\delta$.
\end{lem}
\begin{proof}
By Lemma \ref{lem-step}, we obtain $k\leq mr$, which gives $m\geq t$. Write $U_i=\bigcup_{j=1}^i S_j$ for $i\in [m]$. Since only consecutive local protection sets
may meet, Corollary~\ref{coro-key1} gives
\begin{equation}\label{new-coordinates}
 |S_i\setminus U_{i-1}|=|S_i\setminus S_{i-1}|\geq\delta
 \quad(2\leq i\leq m).
\end{equation}
Let $h=k-\rank(U_{t-1})$. Then, we have $h>0$ by Theorem \ref{rank-proof}. Let $P_i=U_t\backslash S_i$. Applying Theorem \ref{rank-proof} again, we obtain $\rank(U_t)>\rank(P_i)$, which implies $\rank(U_{i+1})>\rank(U_{i})$ for $i\in [t-1]$. Hence, the sets $\{U_i\}_{i\in [t-1]}$ satisfy the conditions of Corollary \ref{rigidity}, which implies $|U_{t-1}|-\rank(U_{t-1})=(t-1)(\delta-1)$, i.e.,
\[
 |U_{t-1}|=k-h+(t-1)(\delta-1).
\]
Combining this with the equation \eqref{redundancy}, we obtain
\begin{align}\label{count-x1}
n-|U_{t-1}|=d+h-1.
\end{align}
Using Condition~(A) in \eqref{conditionA}, we have $n-|U_{t-1}|
   =\sum_{i=t}^m |S_i\setminus U_{i-1}|$. By Lemma \ref{lem-step} and Theorem \ref{rank-proof}, we obtain $|S_t\setminus U_{t-1}|\geq h+\delta-1$. Since we have shown $|S_i\setminus U_{i-1}|\geq \delta$ for $t+1\leq i\leq m$,
\begin{align}\label{count-x2}
n-|U_{t-1}|
   =\sum_{i=t}^m |S_i\setminus U_{i-1}|
   \geq h+\delta-1+(m-t)\delta .
\end{align}
Combining \eqref{count-x1} with \eqref{count-x2},
\[
 d+h-1\geq h+\delta-1+(m-t)\delta,
\]
which is equivalent to $(m-t+1)\delta\leq d$. Hence, the inequality \eqref{cover-bound} holds.
\end{proof}

This result leads to the following cases:
\begin{enumerate}[label=(\arabic*)]
 \item $d<2\delta$, in which case the decomposition is minimal.
 \item $d=2\delta$ and $m=t$, in which case the decomposition is minimal.
 \item $d=2\delta$ and $m=t+1$ with a nonminimal decomposition, which we call the exceptional case.
\end{enumerate}
We first consider the first two cases.

\subsection{A characterization of minimal decompositions in the first two cases}\label{uniform}
In this subsection, we assume that $m=t$ in Condition~(A) in \eqref{conditionA}, i.e., we study minimal decompositions. Based on \cite[Theorem 4.2]{ZhouCao2025-Opt}, we give a more precise characterization of minimal decompositions.

For the cover by local protection sets in \eqref{conditionA}, put $P_i=S_i\setminus\bigcup_{j\ne i,j\in [t]}S_j$. Write
\[
 E_i=S_i\cap S_{i+1}\quad(1\leq i<m),\qquad
 E_0=E_t=\varnothing,\qquad p_i=|P_i|,\quad e_i=|E_i|.
\]
By \eqref{conditionA}, $S_i=E_{i-1}\sqcup P_i\sqcup E_i$
and $n_i=|S_i|=e_{i-1}+p_i+e_i$. Permute the coordinates into
the order
\begin{equation}\label{block-order1}
 P_1,\ E_1,\ P_2,\ E_2,\ \ldots,\ E_{t-1},\ P_t .
\end{equation}
On $S_i$, write the local parity-check matrix for $\mathcal{C}|_{S_i}$ as $A_i=(A_i^-,A_i^0,A_i^+)$. By Theorem \ref{mdsp}, $\mathcal{C}|_{S_i}$ is an MDS code with minimum distance $\delta$. Thus $A_i$ has $\delta-1$ rows, and every $\delta-1$ columns are independent.

Stack the zero extensions of $A_i$ to form $H_0$ whose rows lie in $\mathcal{C}^{\perp_\text{E}}$. Using Theorem \ref{rank-proof}, one can show that $H_0$ has rank $t(\delta-1)$. Extending the rows of $H_0$ to a basis of $\mathcal{C}^{\perp_\text{E}}$ gives
\begin{equation}\label{check-basis}
 H=\begin{pmatrix}H_0\\ B\end{pmatrix},\qquad
 \ell=n-k-t(\delta-1)=d-\delta.
\end{equation}

Here $B$ has $\ell$ rows. For a block $J$ of \eqref{block-order1},
write $B_J$ for the submatrix of $B$ whose columns are indexed by $J$. For $1\leq i<t$, put
\begin{equation}\label{pair-matrix}
 T_i=P_i\sqcup E_i\sqcup P_{i+1},\qquad
 M_i=\begin{pmatrix}
 A_i^0&A_i^+&0\\
 0&A_{i+1}^-&A_{i+1}^0\\
 B_{P_i}&B_{E_i}&B_{P_{i+1}}
 \end{pmatrix}.
\end{equation}

The threshold $2\delta$ has a second use here. If a word has
weight below $2\delta$, it cannot be nonzero on two disjoint
local sets. Under Condition~(A) in \eqref{conditionA}, all positions of such a word
therefore lie in one private block or in the three blocks
associated with two consecutive sets. This reduces the
distance check to the following small matrices.

\begin{thm}\label{adjacent}
Let $\mathcal{C}$ be an optimal $(r,\delta)$-LRC admitting a minimal decomposition such that $d(\mathcal{C})\leq 2\delta$, with a parity-check matrix $H$ as in \eqref{check-basis}. Then the parity-check matrix $H$ satisfies the following conditions:
\begin{itemize}
\item[(i)] $A_{i}$ is an $(\delta-1)\times n_i$ matrix for some $n_i\in \mathbb{N}^+$;

\item[(ii)] $B_i$ is an $l \times v_i$ matrix for some $l\leq \delta,v_i\in \mathbb{N}^+$;

\item [(iii)] Each code $\mathcal{C}_{i}$ with a generator matrix $A_i$ is an MDS code with parameters $[n_i\leq (r+\delta-1),\delta-1,n_i-\delta+2]_{q}$;

\item[(iv)]  Every $\delta+l-1$ columns of $M_i$ given in \eqref{pair-matrix} are independent for $i\in [t]$.
\end{itemize}
Conversely, any code $\mathcal{C}$ with a parity-check matrix $H$ as in Eq. (\ref{check-basis}) that satisfies conditions (i)-(iv) above must be an optimal $(r,\delta)$-LRC which admits a minimal decomposition with $d(\mathcal{C})\leq 2\delta$.
\end{thm}
\begin{proof}
By \cite[Theorem 4.2]{ZhouCao2025-Opt}, we only need to show that condition (iv) is equivalent to $d(\mathcal{C})=\delta+l$. Note that condition (iii) ensures that the code $\mathcal{C}$ is an $(r,\delta)$-LRC. Using this and the Singleton-like bound, one can obtain $d(\mathcal{C})\leq \delta+l$. Thus, we only need to show that condition (iv) implies $d(\mathcal{C})\geq \delta+l$.

Suppose that the matrix $H$ satisfies the above conditions (i)-(iv). Assume $H\mathbf{x}^\top=0$ with $0<\wt(\mathbf{x})<\delta+l$, and let
$J=\supp(\mathbf{x})$. Let $S_i$ be the set of column indices of $A_i$. Call $S_i$ active if $J\cap S_i\ne\varnothing$. Since $H\mathbf{x}^\top=0$, we have
\[
 A_i \mathbf{x}_{S_i}^\top=\mathbf{0},
\]
which implies $|J\cap S_j|\geq\delta$ for every active set, by condition (iii). If there are two active sets $S_i,S_j$ such that $|i-j|>1$, then
we have $|J|\geq |J\cap S_i|+|J\cap S_j|\geq2\delta$, which implies $\wt(\mathbf{x})\geq 2\delta\geq \delta+l $, contradicting the assumption. Hence there is either one active set
or two consecutive active sets $S_i,S_{i+1}$.

If only $S_i$ is active, then $J\subseteq T_i$ by definition. If $S_i,S_{i+1}$ are active, then $J\subseteq T_i$, since $E_{i-1}$ and $E_{i+1}$ cannot meet $J$.
In both cases, we have $J\subseteq T_i$. By condition (iv), any $\delta+l-1$ columns of $H_{T_i}=M_i$ are linearly independent, which implies $\wt(\mathbf{x})\geq \delta+l$, contradicting the assumption. Hence, $\wt(\mathbf{x})\geq \delta+l$ for any nonzero codeword $\mathbf{x}$. This implies $d(\mathcal{C})\geq \delta+l$.
\end{proof}

\subsection{Three exceptional cases for \texorpdfstring{$d=2\delta$}{d = 2 delta} and \texorpdfstring{$m=t+1$}{m=t+1}}
Next, we focus on the case $d=2\delta$ and $m=t+1$. In this subsection, we assume that $m=t+1$ and $d=2\delta$.

We will follow the treatment of parity-check matrices in Subsection~\ref{uniform}. For the cover by local protection sets in \eqref{conditionA}, put $P_i=S_i\setminus\bigcup_{j\ne i,j\in [t+1]}S_j$. Write
\[
 E_i=S_i\cap S_{i+1}\quad(1\leq i<t+1),\qquad
 E_0=E_{t+1}=\varnothing,\qquad p_i=|P_i|,\quad e_i=|E_i|.
\]
By \eqref{conditionA}, $S_i=E_{i-1}\sqcup P_i\sqcup E_i$
and $n_i=|S_i|=e_{i-1}+p_i+e_i$. Permute the coordinates into
the order
\begin{equation}\label{block-order}
 P_1,\ E_1,\ P_2,\ E_2,\ \ldots,\ E_{t},\ P_{t+1}.
\end{equation}
On $S_i$, write the local parity-check matrix for $\mathcal{C}|_{S_i}$ as $A_i=(A_i^-,A_i^0,A_i^+)$. By Theorem \ref{mdsp}, $\mathcal{C}|_{S_i}$ is an MDS code with minimum distance $\delta$. The difference between the case $m=t$ and the case $m=t+1$ is as follows. Stack the zero extensions of $A_i$ to form $H_0$ whose rows lie in $\mathcal{C}^{\perp_\text{E}}$. Using Theorem \ref{rank-proof} again, one can show that $H_0$ has rank $(t+1)(\delta-1)$, which differs from the previous case $m=t$ in Subsection~\ref{uniform}. Extending the rows of $H_0$ to a basis of $\mathcal{C}^{\perp_\text{E}}$ gives
\begin{equation}\label{check-basis-add}
 H=\begin{pmatrix}H_0\\ B\end{pmatrix},
\end{equation}
where $B$ has only one row due to $n-k=(t+1)(\delta-1)+1$, which is also different from the previous case $m=t$ in Subsection~\ref{uniform}. For a block $J$ of \eqref{block-order}, we also write $B_J$ for the submatrix of $B$ whose columns are indexed by $J$.

Next, we derive some restrictions for the exceptional cases.

\begin{prop}\label{thm-class21}
For an optimal $(r,\delta)$-LRC with parameters $[n,k,2\delta]_q$ satisfying Condition~(A) in \eqref{conditionA} and $m=t+1$, we have $p_i\leq\delta$ for $i\in [t+1]\backslash \{1,2\}$ and $p_1=p_{t+1}=\delta$. If $r>1$, then $t\leq3$. Moreover,
\begin{enumerate}[label=(\roman*)]
 \item If $r>1$ and $t=2$, then $k=r+1$, $n=r+3\delta-1$ and
 \begin{equation}\label{three-widths}
 p_1=p_3=\delta,\qquad e_1+p_2+e_2=L,\qquad
 0\leq p_2\leq\delta,\qquad 0\leq e_1,e_2\leq r-1 .
 \end{equation}
 \item If $r>1$ and $t=3$, then $k=2r+1$, $n=2r+4\delta-2$ and
 \begin{equation}\label{four-widths}
 p_1=p_2=p_3=p_4=\delta,\qquad
 e_1=e_3=r-1,\qquad e_2=0 .
 \end{equation}
\end{enumerate}
\end{prop}
\begin{proof}
Recall the set $P_i=S_i\setminus\bigcup_{j\ne i,j\in [t]}S_j$. Let $H_{P_i}$ be the submatrix of $H$ given in \eqref{check-basis-add} restricted to the columns indexed by $P_i$. Then, the only possibly nonzero rows of $H_{P_i}$ are the $\delta-1$ rows of $A_i^0$ and the row $B_{P_i}$, where $B_{P_i}$ is the submatrix of $B$ restricted to the columns indexed by $P_i$.    If
$p_i\geq\delta+1$, choose any $\delta+1$ columns of $H_{P_i}$. Their rank is
at most $(\delta-1)+1=\delta$, contradicting $d=2\delta$ since
$\delta+1\leq2\delta-1$. Hence, we have $p_i\leq\delta$. At the two ends,
$P_1=S_1\setminus S_2$ and $P_{t+1}=S_{t+1}\setminus S_{t}$. Thus,
Corollary~\ref{coro-key1} gives $p_1=p_{t+1}=\delta$.

Since $S_i\cap S_j=\varnothing$ for $|i-j|>1$, we have $\sum_{i\in [t+1]}|P_i|=2n-\sum_{i\in [t+1]}|S_i|$. From this, we obtain
\begin{equation}\label{double-count}
 2n=\sum_{i=1}^{t+1}(n_i+p_i)\leq(t+1)(L+\delta).
\end{equation}
Combining this with $n=k+t(\delta-1)+\delta$, we obtain $2k\leq(t+1)r+t-1$. Since $k\geq(t-1)r+1$, we get
\[
 2(t-1)r+2 \leq(t+1)r+t-1.
\]
Hence, we have $(t-3)(r-1)\leq 0$. Thus $r>1$ implies $t\leq3$.

For $t=2$, the sets $P_1,S_2,P_3$ partition $[n]$. Therefore
\[
 k+3\delta-2=n=2\delta+n_2\leq2\delta+L,
 \qquad r+1\leq k\leq L-\delta+2=r+1.
\]
These equalities imply $k=r+1$ and $n_2=L$. The bounds $n_1,n_3\leq L$ give
$e_1,e_2\leq r-1$.

For $t=3$, since we have shown
\[
 2k\leq(t+1)r+t-1=4r+2,
 \qquad k\geq (t-1)r+1=2r+1,
\]
we obtain $k=2r+1$. Hence, $n=2r+4\delta-2$. Combining this with equality \eqref{double-count}, we obtain $n_i=L$ and $p_i=\delta$ for $i\in [4]$. From $n_1=p_1+e_1$ and
$n_4=p_4+e_3$ we get $e_1=e_3=r-1$. Substituting into
$n_2=e_1+p_2+e_2$ gives $e_2=0$.
\end{proof}

Next, we consider the remaining case $r=1$.
\begin{prop}\label{thm-class2}
An optimal $(1,\delta)$-LRC with parameters $[n,k,2\delta]_q$ satisfying Condition~(A) in \eqref{conditionA} and $m=t+1$ has a parity-check matrix of the form
\begin{equation}\label{pari-form3}
 H=\begin{pmatrix}
 A_1&0&\cdots&0\\
 0&A_2&\cdots&0\\
 \vdots&\vdots&\ddots&\vdots\\
 0&0&\cdots&A_{t+1}\\
 \mathbf b_1&\mathbf b_2&\cdots&\mathbf b_{t+1}
 \end{pmatrix}
\end{equation}
satisfying the following conditions:
\begin{itemize}
\item[(i)] $A_{i}$ is an $(\delta-1)\times \delta$ matrix for $i\in [t+1]$;

\item[(ii)] $\mathbf b_i$ is a $1 \times \delta$ matrix for $i\in [t+1]$;

\item [(iii)] Each code $\mathcal{C}_{i}$ with a parity-check matrix $A_i$ is an MDS code with parameters $[\delta,\delta-1,2]_q$ for $i\in [t+1]$;

\item[(iv)]  $\det\begin{pmatrix}A_i\\ \mathbf b_i\end{pmatrix}\ne 0
 \quad (i\in [t+1])$.
\end{itemize}
Conversely, any code $\mathcal{C}$ with a parity-check matrix $H$ as in Eq. (\ref{pari-form3}) that satisfies conditions (i)-(iv) above must be an optimal $(1,\delta)$-LRC with parameters $[n,k,2\delta]_q$ satisfying Condition~(A) in \eqref{conditionA} and $m=t+1$. Moreover, we have $n=(t+1)\delta, k=t$ in this case.
\end{prop}
\begin{proof}
For necessity, note that $t=k$, and $n_i\leq \delta$ in this case. Using Corollary~\ref{coro-key1} and Proposition \ref{thm-class2}, we obtain $n_i=p_i=\delta$. This implies $S_i\cap S_j=\varnothing$ for $i\neq j$. Hence, the parity-check matrix $H$ of the code has the form \eqref{pari-form3}. By the previous discussion, the conditions (i)-(iii) hold. Moreover, condition (iv) also holds since $d=2\delta$.

Conversely, conditions (i)-(iii) ensure that $\mathcal{C}$ is a $(1,\delta)$-LRC. From this, one can further obtain $d(\mathcal{C})\leq 2\delta$ by the Singleton-like bound. As in the proof of Theorem \ref{adjacent}, we can use condition (iv) to obtain $d(\mathcal{C})\geq 2\delta$. Hence, we have $d(\mathcal{C})= 2\delta$. By the definition of $H$, the code $\mathcal{C}$ satisfies Condition~(A) in \eqref{conditionA}.

Moreover, by the preceding discussion, conditions (i)-(iv) yield an optimal $(1,\delta)$-LRC with parameters
$[(t+1)\delta,t,2\delta]_q$.
\end{proof}

Next, we return to the case $t=2,3$ in Proposition \ref{thm-class2}, and give a more detailed characterization of the corresponding parity-check matrices.

\begin{prop}\label{lem-lowrank1}
For an optimal $(r,\delta)$-LRC with parameters $[n,k,2\delta]_q$ satisfying Condition~(A) in \eqref{conditionA} with $m=t+1$ and $r>1$, the following statements hold:
\begin{itemize}
\item[(1)] If $t=2$, then the code has a parity-check matrix of the form
\begin{equation}\label{pari-form2-x1}
 H=\left(\begin{array}{ccccc}
 A_{1,1}&A_{1,2}&0&0&0\\
 0&A_{2,1}&A_{2,2}&A_{2,3}&0\\
 0&0&0&A_{3,1}&A_{3,2}\\ \hline
 \mathbf b_1&\mathbf b_2&\mathbf b_3&\mathbf b_4&\mathbf b_5
 \end{array}\right)
\end{equation}
satisfying
\begin{itemize}
\item[(i)] the matrices $A_{i,j}$ satisfy
\begin{align}
 \Row(A_{i,1},A_{i,2})&\text{ is an MDS code with parameters }[n_i,\delta-1,n_i-\delta+2]_q,\label{condition-x11-ad1}\\
 \Row(A_{2,1},A_{2,2},A_{2,3})&\text{ is an MDS code with parameters }[L,\delta-1,L-\delta+2]_q
   ,\label{condition-x11-ad2}
\end{align}
where $n_1=\delta+e_1$ and $n_3=\delta+e_2$, and $e_i,p_i$ satisfy the equalities in \eqref{three-widths}, and $\Row(A_{i,1},A_{i,2})$ means the code generated by $(A_{i,1},A_{i,2})$, with analogous notation in the other cases.

\item[(ii)] the following matrices generate MDS codes
    \begin{equation}\label{condition-x12-ad3}
 G_1=\begin{pmatrix}
 A_{1,1}&A_{1,2}&0\\
 0&A_{2,1}&A_{2,2}\\
 \mathbf b_1&\mathbf b_2&\mathbf b_3
 \end{pmatrix},\qquad
 G_2=\begin{pmatrix}
 A_{2,2}&A_{2,3}&0\\
 0&A_{3,1}&A_{3,2}\\
 \mathbf b_3&\mathbf b_4&\mathbf b_5
 \end{pmatrix},
\end{equation}
whose parameters are given by
$[N_i,2\delta-1,N_i-2\delta+2]_q$, respectively, where
\begin{equation}\label{three-pair-lengths}
 N_1=\delta+e_1+p_2=\delta+L-e_2,\qquad
 N_2=p_2+e_2+\delta=\delta+L-e_1 .
\end{equation}
\end{itemize}
Here, we use the same notation for $e_i,p_i$ as in the first paragraph. Conversely, if a code has a parity-check matrix of the form given in \eqref{pari-form2-x1} satisfying (i)-(ii), then it is an optimal $(r,\delta)$-LRC with parameters $[n,k,2\delta]_q$ satisfying Condition~(A) in \eqref{conditionA} and $m=3$.
\item[(2)] If $t=3$, then the code has a parity-check matrix of the form
\begin{equation}\label{pari-form2-y1}
 H=\left(\begin{array}{ccc|ccc}
 B_{1,1}&B_{1,2}&0&0&0&0\\
 0&B_{2,1}&B_{2,2}&0&0&0\\
 0&0&0&B_{3,1}&B_{3,2}&0\\
 0&0&0&0&B_{4,1}&B_{4,2}\\ \hline
 \mathbf c_1&\mathbf c_2&\mathbf c_3&
 \mathbf c_4&\mathbf c_5&\mathbf c_6
 \end{array}\right).
\end{equation}
satisfying
\begin{itemize}
\item[(I)] the matrices $B_{i,j}$ satisfy
\begin{equation}\label{condition-x11-ad4}
 \Row(B_{i,1},B_{i,2})\text{ is }
 [L,\delta-1,L-\delta+2]_q\text{ MDS}\quad (1\leq i\leq4).
\end{equation}

\item[(II)] the following matrices generate MDS codes
    \begin{equation}\label{condition-x12-ad6}
\begin{gathered}
 G_1=\begin{pmatrix}
 B_{1,1}&B_{1,2}&0\\
 0&B_{2,1}&B_{2,2}\\
 \mathbf c_1&\mathbf c_2&\mathbf c_3
 \end{pmatrix},\qquad
 G_3=\begin{pmatrix}
 B_{3,1}&B_{3,2}&0\\
 0&B_{4,1}&B_{4,2}\\
 \mathbf c_4&\mathbf c_5&\mathbf c_6
 \end{pmatrix},\\[3pt]
 G_2=\begin{pmatrix}
 B_{2,2}&0\\
 0&B_{3,1}\\
 \mathbf c_3&\mathbf c_4
 \end{pmatrix}.
\end{gathered}
\end{equation}
whose parameters are given by
$[N_i,2\delta-1,N_i-2\delta+2]_q$, respectively, where
$N_1=N_3=2\delta+r-1$ and $N_2=2\delta$. Conversely, if a code has a parity-check matrix of the form given in \eqref{pari-form2-y1} satisfying (i)-(ii), then it is an optimal $(r,\delta)$-LRC with parameters $[n,k,2\delta]_q$ satisfying Condition~(A) in \eqref{conditionA} and $m=4$.
\end{itemize}
\end{itemize}
\end{prop}

\begin{proof}
We first prove necessity for $t=2$, and necessity for $t=3$ can be shown similarly. Proposition~\ref{thm-class2} implies condition (i). For condition (ii), we only need to show that the codes generated by $G_1,G_2$ are MDS codes by Proposition~\ref{thm-class2}. Let $\mathcal{C}_1$ be the code generated by $G_1$. Then, its length is $l(\mathcal{C}_1)=\delta+e_1+p_2$. Since $e_1+p_2+e_2=L$ and $e_2\leq r-1$, we have $e_1+p_2\geq \delta$. This implies $l(\mathcal{C}_1)\geq 2\delta$. Combining this with the fact that any $2\delta-1$ columns of $H$ given in \eqref{pari-form2-x1} are linearly independent, we conclude that $\mathcal{C}_1$ is an MDS code. Similarly, one can show that $\mathcal{C}_2$ is also an MDS code, where $\mathcal{C}_2$ is generated by $G_2$.

Next, we prove sufficiency for $t=2$, and sufficiency for $t=3$ can be shown similarly. By condition (i), the code $\mathcal{C}$ whose parity-check matrix is given by \eqref{pari-form2-x1} is an $(r,\delta)$-LRC. From this, one can obtain $d(\mathcal{C})\leq 2\delta$ by the Singleton-like bound. Next, we show $d(\mathcal{C})\geq 2\delta$. Denote the column index set of the submatrix $(A_{1,1},A_{1,2})$ (resp. $(A_{3,1},A_{3,2})$) of $H$ by $T_1$ (resp. $T_2$). Take any $2\delta-1$ columns of $H$ denoted by $\mathbf{h}_{i_1},\ldots, \mathbf{h}_{i_{2\delta-1}}$, and let $S=\{i_1,\ldots,i_{2\delta-1}\}$. Assume $\sum_{i\in [2\delta-1]}\lambda_i \mathbf{h}_i=\mathbf{0}$ for some $\lambda_i\in \mathbb{F}$. Since $|S|=2\delta-1$ and $(T_1\cap S)\cap (T_2\cap S)=\varnothing$, we know $|(T_1\cap S)|\leq \delta-1$ or $|(T_2\cap S)|\leq \delta-1$. If $|(T_1\cap S)|\leq \delta-1$. Then we have $\lambda_i=0$ for all $i\in T_1$ due to condition (i). Since the code generated by $G_2$ is an MDS code, we can further obtain $\lambda_i=0$ for all $i\in [n]\backslash T_1$. This implies that $\mathbf{h}_{i_1},\ldots, \mathbf{h}_{i_{2\delta-1}}$ are linearly independent. Similarly, if $|(T_2\cap S)|\leq \delta-1$, then we can also obtain that $\mathbf{h}_{i_1},\ldots, \mathbf{h}_{i_{2\delta-1}}$ are linearly independent. From this, we obtain $d(\mathcal{C})\geq 2\delta$. Thus, $d(\mathcal{C})=2\delta$. From the parity-check matrix $H$, we see that the code $\mathcal{C}$ satisfies Condition~(A) in \eqref{conditionA} and $m=3$.
\end{proof}

\subsection{The five classes of parity-check matrices}
In this subsection, we combine the results of the preceding subsections and obtain five classes of parity-check matrices.
\begin{thm}\label{main-thm-x1}
Let $\mathcal C$ be an optimal $[n,k,d]_q$ $(r,\delta)$-LRC with
$k>r$ and $d\leq2\delta$ satisfying Condition~(A). Set $t=\lceil k/r\rceil$. Then, $\mathcal C$ belongs to one of the following five cases:
\begin{enumerate}[label=(\arabic*)]
 \item If $d<2\delta$, then $\mathcal C$ admits a minimal decomposition with a parity-check matrix of the form \eqref{check-basis} satisfying conditions (i)-(iv) of Theorem \ref{adjacent}.
 \item If $d=2\delta$ and $r=1$, then $\mathcal C$ has parameters
 $[(t+1)\delta,t,2\delta]_q$ and a parity-check matrix of the form
 \eqref{pari-form3}.
 \item If $d=2\delta$ and $r>1$, the following cases arise.
 \begin{enumerate}[label=(3.\arabic*)]
 \item[(3.1)] If $t=2$, then $\mathcal C$ admits a minimal decomposition with a parity-check matrix of the form \eqref{check-basis} satisfying conditions (i)-(iv) of Theorem \ref{adjacent} or has a parity-check matrix of the form \eqref{pari-form2-x1}. In the latter case, it has parameters $[r+3\delta-1,r+1,2\delta]_q$.
 \item[(3.2)] If $t=3$, then $\mathcal C$ admits a minimal decomposition with a parity-check matrix of the form \eqref{check-basis} satisfying conditions (i)-(iv) of Theorem \ref{adjacent} or has a parity-check matrix of the form \eqref{pari-form2-y1}. In the latter case, it has parameters $[2r+4\delta-2,2r+1,2\delta]_q$.
 \item[(3.3)] If $t\geq4$, then $\mathcal C$ admits a minimal decomposition with a parity-check matrix of the form \eqref{check-basis} satisfying conditions (i)-(iv) of Theorem \ref{adjacent}.
 \end{enumerate}
\end{enumerate}
Conversely, if a code belongs to one of these five classes, then it is an optimal $(r,\delta)$-LRC with minimum distance $d\leq 2\delta$ satisfying Condition~(A) in \eqref{conditionA}.
\end{thm}

\begin{proof}
If $d<2\delta$, then $\mathcal C$ admits a minimal decomposition with a parity-check matrix of the form \eqref{check-basis} satisfying conditions (i)-(iv) of Theorem \ref{adjacent} by Lemma \ref{lem-2de} and Theorem \ref{adjacent}, and vice versa.

If $d=2\delta$ and $r=1$, then $\mathcal C$ has parameters
 $[(t+1)\delta,t,2\delta]_q$ and a parity-check matrix of the form
 \eqref{pari-form3} by Proposition \ref{thm-class2}, and vice versa.

If $d=2\delta$ and $r>1$, then $\mathcal C$ falls into one of the cases (3.1)-(3.3) by Propositions \ref{thm-class21},  \ref{lem-lowrank1}, and vice versa.

\end{proof}
In the next subsection, we give examples showing that each of the five classes is nonempty.

\subsection{Examples of each class in Theorem~\ref{main-thm-x1}}\label{ex-five}
Each example identifies the cover and checks the relevant
matrix conditions.

\begin{example}[Case (1) of Theorem \ref{main-thm-x1}]\label{ex-min1}
Consider the code $\mathcal{C}$ with the following parity-check matrix over $\mathbb{F}_{11}$
\[
 H=\left(\begin{array}{ccc|c|ccc}
 1&1&1&1&0&0&0\\
 0&0&0&1&1&1&1\\ \hline
 1&2&3&4&5&6&7
 \end{array}\right).
\]
Then, $\mathcal{C}$ is an optimal $(3,2)$-LRC with parameters $[7,4,3]_{11}$ by Theorem \ref{adjacent} or by direct verification. It belongs to Case~(1) of Theorem \ref{main-thm-x1}.
\end{example}

\begin{example}[Case (2) of Theorem \ref{main-thm-x1}]\label{ex-caseII}
Consider the code $\mathcal{C}$ with the following parity-check matrix over $\mathbb{F}_{2}$
\[
 H=\left(\begin{array}{cc|cc|cc}
 1&1&0&0&0&0\\
 0&0&1&1&0&0\\
 0&0&0&0&1&1\\ \hline
 0&1&0&1&0&1
 \end{array}\right).
\]
Then, $\mathcal{C}$ is an optimal $(1,2)$-LRC with parameters $[6,2,4]_2$ by Proposition \ref{thm-class2} or by direct verification. It belongs to Case~(2) of Theorem \ref{main-thm-x1}.
\end{example}

\begin{example}[Case (3.1) of Theorem \ref{main-thm-x1}]\label{ex-caseIII}
We will give two examples for Case~(3.1) of Theorem \ref{main-thm-x1} as follows.

Let $\mathbb F=\mathbb F_{16}$ with primitive element $\alpha$ such that $\alpha^4+\alpha+1=0$. Put $\omega=\alpha^3$. Consider the code $\mathcal{C}$ with the following parity-check matrix over $\mathbb{F}$
\[
 H=\left(\begin{array}{rrr|rr|r|rr|rrr}
1&1&1&1&1&0&0&0&0&0&0\\
1&\omega&\omega^2&\omega^3&\omega^4&0&0&0&0&0&0\\
0&0&0&1&1&1&1&1&0&0&0\\
0&0&0&\omega^3&\omega^4&1&\omega&\omega^2&0&0&0\\
0&0&0&0&0&0&1&1&1&1&1\\
0&0&0&0&0&0&\omega&\omega^2&1&\omega^3&\omega^4\\
\hline 1&\omega^2&\omega^4&\omega^6&\omega^8&1&\omega^2&\omega^4&1&\omega^6&\omega^8
 \end{array}\right).
\]
By Proposition~\ref{lem-lowrank1} or by a computation in Magma, the code $\mathcal{C}$ is an optimal $(3,3)$-LRC with parameters $[11,4,6]_{16}$. It belongs to Case~(3.1) of Theorem \ref{main-thm-x1}. Moreover, it does not admit a minimal decomposition because of its length.

Next, we give another example for Case~(3.1) of Theorem \ref{main-thm-x1}. Let $\mathbb F=\mathbb F_9$ and let $u$ be primitive in
$\mathbb F_9$. Set $\mathbf a=(1,1)$ and $\mathbf b_j=(u^{2j},u^{2j+1})$ for $0\leq j\leq 3$. Consider the code $\mathcal{C}$ with the following parity-check matrix over $\mathbb{F}$
\[
 H=\begin{pmatrix}
 \mathbf a&\mathbf a&0&0\\
 0&\mathbf a&\mathbf a&0\\
 0&0&\mathbf a&\mathbf a\\
 \mathbf b_0&\mathbf b_1&\mathbf b_2&\mathbf b_3
 \end{pmatrix}.
\]
By Proposition~\ref{lem-lowrank1} or by direct verification, the code $\mathcal{C}$ is
an optimal $(3,2)$-LRC with parameters $[8,4,4]_9$ belonging to Case~(3.1) of Theorem \ref{main-thm-x1}. It admits a minimal decomposition and also has a parity-check matrix of the form \eqref{check-basis} with parameters $[2r+4\delta-2,2r+1,2\delta]_q=[8,4,4]_9$.
\end{example}

\begin{example}[Case (3.2) of Theorem \ref{main-thm-x1}]\label{ex-caseIV}
We will give two examples for case (3.2) of Theorem \ref{main-thm-x1} as follows.
Let $\mathbb F=\mathbb F_4$ and let $u$ be primitive in
$\mathbb F$. Set
\begin{equation}\label{ex-caseIV-blocks}
 \mathbf a=(1,1,1,1),\qquad
 B=\begin{pmatrix}
 1&u&u^2&u^3\\
 1&u^2&u^4&u^6
 \end{pmatrix}.
\end{equation}
Consider the code $\mathcal{C}$ with the following parity-check matrix over $\mathbb{F}$
\[
 H=\begin{pmatrix}
 \mathbf a&0&0\\
 0&\mathbf a&0\\
 0&0&\mathbf a\\
 B&B&B
 \end{pmatrix}.
\]
By Theorem~\ref{adjacent} or by direct verification, the code $\mathcal{C}$ is
an optimal $(3,2)$-LRC with parameters $[12,7,4]_4$ belonging to Case~(3.2) of Theorem \ref{main-thm-x1}. It also admits a minimal decomposition.

Next, we give another example for case (3.2) of Theorem \ref{main-thm-x1}.
Consider the code $\mathcal{C}$ over $\mathbb F_{13}$ with the following parity-check matrix
\begin{equation}\label{ex-gener1}
 H=\left(\begin{array}{rr|rr|rr|rr|rr|rr}
 1&1&1&1&0&0&0&0&0&0&0&0\\
 0&0&1&1&1&1&0&0&0&0&0&0\\
 0&0&0&0&0&0&1&1&1&1&0&0\\
 0&0&0&0&0&0&0&0&1&1&1&1\\ \hline
 1&2&3&4&5&6&7&8&9&10&11&12
 \end{array}\right).
\end{equation}
By Proposition~\ref{lem-lowrank1} or by a computation in Magma, the code $\mathcal{C}$ is an optimal $(3,2)$-LRC with parameters $[12,7,4]_{13}$. It belongs to Case~(3.2) of Theorem \ref{main-thm-x1}. Moreover, we will show that it does not admit a minimal decomposition as follows.

Suppose that there are local protection sets $\{S_i\}_{i\in [3]}$ such that $[12]=\cup_{i\in [3]}S_i$. By counting coordinates, we have $|S_i|=4$ for $i\in [3]$. By Theorem \ref{mdsp}, the code $\mathcal{C}|_{S_i}$ is an MDS code, which implies its dual gives a codeword in $\mathcal{C}^{\perp_{\text{E}}}$ with Hamming weight $4$. Next, we determine all codewords $\mathbf{c}\in \mathcal{C}^{\perp_{\text{E}}}$ with Hamming weight $4$. Let $\mathbf{c}=\sum_{i\in [5]}\lambda_i \mathbf{n}_i$, where $\lambda_i\in \mathbb F_{13}$ and $\mathbf{n}_i$ is the $i$th row of $H$. A direct calculation gives $\lambda_5=0$ due to $\text{wt}(\mathbf{c})=4$. From this, we see that the set $\supp(\mathbf{c})$ must be one of the following sets:
\[
\begin{gathered}
 \{1,2,3,4\},\quad\{1,2,5,6\},\quad\{3,4,5,6\},\\
 \{7,8,9,10\},\quad\{7,8,11,12\},\quad\{9,10,11,12\}.
\end{gathered}
\]
Since no three of these sets form a partition of $[12]$, the assumption $[12]=\cup_{i\in [3]}S_i$ is false. Hence, the code $\mathcal{C}$ does not admit a minimal decomposition.
\end{example}

\begin{example}[Case (3.3) of Theorem \ref{main-thm-x1}]\label{ex-caseV}
Let $\mathbb F=\mathbb F_5$ and set
\begin{equation}\label{ex-caseV-blocks}
 \mathbf a=(1,1,1,1),\qquad
 B=\begin{pmatrix}
 0&1&2&3\\
 0&1&2^2&3^2
 \end{pmatrix}.
\end{equation}
Consider the code $\mathcal{C}$ with the following parity-check matrix over $\mathbb{F}$
\[
 H=\begin{pmatrix}
 \mathbf a&0&0&0\\
 0&\mathbf a&0&0\\
 0&0&\mathbf a&0\\
 0&0&0&\mathbf a\\
 B&B&B&B
 \end{pmatrix}.
\]
By Theorem~\ref{adjacent} or by direct verification, the code $\mathcal{C}$ is
an optimal $(3,2)$-LRC with parameters $[16,10,4]_5$ belonging to Case~(3.3) of Theorem \ref{main-thm-x1}.
\end{example}

The next consequence combines the length bound with the classification of five
cases.

\begin{cor}\label{coro-inf}
Let $\{\mathcal C_j\}_{j\in \mathbb{N}^+}$ be a sequence of optimal
$(r,\delta)$-LRCs over a fixed field with fixed $r,\delta,d$
and lengths tending to infinity. Then $d\leq2\delta$. If each
code satisfies Condition~(A) in \eqref{conditionA}, then $\mathcal C_j$
admits a minimal decomposition when $d<2\delta$ or when
$d=2\delta$ and $r>1$ for all $j>m$ with some fixed $m$.
\end{cor}
\begin{proof}
Theorem~\ref{len-estimate} gives $d\leq2\delta$.
Once $t\geq4$, cases~(3.1) and~(3.2) of Theorem~\ref{main-thm-x1}
are excluded. This proves the claim.
\end{proof}

\section{Application of the Classification to Quantum \texorpdfstring{$(r,\delta)$}{(r, delta)}-LRCs}\label{sec:quantum}
We now apply Theorem~\ref{main-thm-x1} to dual-containing
optimal $(r,\delta)$-LRCs with minimum distance $d\leq2\delta$.

First, we give the following refinement of \cite[Lemma 3.1]{ZM2026}.
\begin{lem}\label{basic-ineq}
Let $\mathcal C$ be an $(r,\delta)$-LRC with parameters $[n,k,d]_q$. If $\mathcal C^{\perp_\emph{E}}\subseteq\mathcal C$ (resp. $\mathcal C^{\perp_\emph{H}}\subseteq\mathcal C$) and $S$ is a local
protection set, then
\begin{equation}\label{local-dual-bound}
 d\leq |S|-\delta+2\leq r+1.
\end{equation}
\end{lem}
\begin{proof}
We only show the Euclidean dual-containing case and the Hermitian dual-containing case can be proved similarly. By definition, the code $\mathcal C|_S$ has parameters $[|S|,k_S,\geq \delta]_q$, where $k_S$ is the dimension. By the Singleton bound, we have $k_S+1\leq |S|-\delta+2\leq r+1$. This implies $d(\mathcal C|_S^{\perp_{\text{E}}})\leq |S|-\delta+2\leq r+1$. Any codeword $\mathbf{c}\in \mathcal C|_S^{\perp_{\text{E}}}$ can be extended to a codeword in $\mathcal{C}^{\perp_{\text{E}}}$ by inserting zeros at the coordinates in $[n]\backslash S$. Hence, we have $d(\mathcal{C})\leq d(\mathcal{C}^{\perp_{\text{E}}})\leq |S|-\delta+2\leq r+1$, as required.
\end{proof}
Combining this lemma with the classification in Theorem \ref{main-thm-x1}, we obtain the following result.

\begin{thm}\label{main-thm-quantum}
Let $\mathcal{C}$ be an optimal Euclidean (resp.\ Hermitian)
dual-containing $(r,\delta)$-LRC with parameters $[n,k,d]_q$
and $d\leq2\delta$. Set $t=\lceil k/r\rceil$. Then:
\begin{itemize}
    \item[(i)] $\mathcal{C}$ admits a minimal decomposition
    if $\mathcal{C}$ satisfies Condition (A) in \eqref{conditionA} and $t\geq4$.
    \item[(ii)] If $C$ in \eqref{setC} is a union of pairwise
    disjoint local protection sets, then $\mathcal{C}$
    admits a minimal decomposition. Moreover, for $d<2\delta$,
    the induced quantum $(r,\delta)$-LRC is impure if and
    only if $n=t(d+\delta-2)$ and $t\geq 3$.
\end{itemize}
\end{thm}

\begin{proof}
For (i), the case~(2) of Theorem~\ref{main-thm-x1} would give $2\delta=d\leq r+1=2$, which is impossible since $\delta\geq2$. If $t\geq4$, cases~(3.1) and~(3.2) are also excluded. The remaining cases~(1) and~(3.3) both imply $m=t$, i.e., $\mathcal{C}$ admits a minimal decomposition.

For (ii), a disjoint cover satisfies Condition~(A) in \eqref{conditionA} in any order. We have already shown that case~(2) of Theorem~\ref{main-thm-x1} cannot occur. The only way to have $m>t$ is to have $m=t+1$ by Theorem~\ref{main-thm-x1}. Both case~(3.1) and case~(3.2) of Theorem~\ref{main-thm-x1} satisfy $d=2\delta$ and $p_1=\delta$ by
Proposition~\ref{thm-class21}. Disjointness gives $S_1=P_1$,
whereas \eqref{local-dual-bound} gives
\[
 |S_1|\geq d+\delta-2=3\delta-2>\delta,
\]
contradicting with $|S_1|=p_1=\delta$. Thus every cover of disjoint local protection sets has exactly $t$ sets, i.e., $\mathcal{C}$
admits a minimal decomposition. By \cite[Theorem 4.4]{ZM2026}, the remaining assertions hold.
\end{proof}
Note that Theorem~\ref{main-thm-quantum}(ii) differs from \cite[Theorem 4.4]{ZM2026} because we do not require the number of above disjoint local protection sets to be exactly \(t\).

\section{Conclusion}\label{sec:conclusion}
For $d>2\delta$, we derived an explicit upper bound on the length of
optimal $(r,\delta)$-LRCs in terms of $q$, $r$, $\delta$, and $d$ alone.
For $d\leq2\delta$ and $k>r$, we showed that optimal $(r,\delta)$-LRCs
satisfying Condition~(A) fall into exactly five classes, each characterized
by its parity-check matrices.
Among these codes, Euclidean or Hermitian dual-containing guarantees
a minimal decomposition whenever $\lceil k/r\rceil\geq4$.


\clearpage
\begin{thebibliography}{99}

\bibitem{Ashikhmin2001Nonbinary}
Alexei Ashikhmin and Emanuel Knill, ``Nonbinary quantum stabilizer codes,'' \emph{IEEE Trans. Inf. Theory}, vol. 47, no. 7, pp. 3065--3072, 2001.

\bibitem{Cai2020}
Han Cai, Ying Miao, Moshe Schwartz, and Xiaohu Tang, ``On optimal locally repairable codes with super-linear length,'' \emph{IEEE Trans. Inf. Theory}, vol. 66, no. 8, pp. 4853--4868, 2020.

\bibitem{Calderbank1996Good}
Arthur Robert Calderbank and Peter Williston Shor, ``Good quantum error-correcting codes exist,'' \emph{Phys. Rev. A}, vol. 54, no. 2, pp. 1098--1105, 1996.

\bibitem{Calderbank1998Quantum}
Arthur Robert Calderbank, Eric Michael Rains, Peter Williston Shor, and Neil James Alexander Sloane, ``Quantum error correction via codes over $\mathrm{GF}(4)$,'' \emph{IEEE Trans. Inf. Theory}, vol. 44, no. 4, pp. 1369--1387, 1998.

\bibitem{Chen2022}
Bin Chen, Weijun Fang, Yueqi Chen, Shu-Tao Xia, Fang-Wei Fu, and Xiangyu Chen, ``Some results on the improved bound and construction of optimal $(r,\delta)$ LRCs,'' in \emph{Proc. IEEE/CIC Int. Conf. Commun. China (ICCC)}, pp. 365--370, 2022.

\bibitem{Fang2020}
Weijun Fang and Fang-Wei Fu, ``Optimal cyclic $(r,\delta)$ locally repairable codes with unbounded length,'' \emph{Finite Fields Appl.}, vol. 63, Art. no. 101650, 2020.

\bibitem{Galindo2024}
Carlos Galindo, Fernando Hernando, Helena Mart\'{i}n-Cruz, and Ryutaroh Matsumoto, ``Quantum $(r,\delta)$-locally recoverable codes,'' \emph{Finite Fields Appl.}, vol. 111, Art. no. 102785, 2026.

\bibitem{Gopalan2012}
Parikshit Gopalan, Cheng Huang, Huseyin Simitci, and Sergey Yekhanin, ``On the locality of codeword symbols,'' \emph{IEEE Trans. Inf. Theory}, vol. 58, no. 11, pp. 6925--6934, 2012.

\bibitem{Gottesman1997Stabilizer}
Daniel Eric Gottesman, ``Stabilizer codes and quantum error correction,'' Ph.D. dissertation, California Institute of Technology, Pasadena, CA, USA, 1997.

\bibitem{Grassl2004On}
Markus Grassl, Thomas Beth, and Martin R\"{o}tteler, ``On optimal quantum codes,'' \emph{Int. J. Quantum Inf.}, vol. 2, no. 1, pp. 55--64, 2004.

\bibitem{Guruswami2018}
Venkatesan Guruswami, Chaoping Xing, and Chen Yuan, ``How long can optimal locally repairable codes be?'' \emph{IEEE Trans. Inf. Theory}, vol. 65, no. 6, pp. 3662--3670, 2019.

\bibitem{Hao2019}
Jie Hao, Kenneth Wing-Ki Shum, Shu-Tao Xia, and Yi-Xian Yang, ``Classification of optimal ternary $(r,\delta)$-locally repairable codes attaining the Singleton-like bound,'' in \emph{Proc. IEEE Int. Symp. Inf. Theory (ISIT)}, pp. 2828--2832, 2019.

\bibitem{Hao2020}
Jie Hao, Shu-Tao Xia, Kenneth Wing-Ki Shum, Bin Chen, Fang-Wei Fu, and Yi-Xian Yang, ``Bounds and constructions of locally repairable codes: Parity-check matrix approach,'' \emph{IEEE Trans. Inf. Theory}, vol. 66, no. 12, pp. 7465--7474, 2020.

\bibitem{Hao2021}
Jie Hao, Kenneth Wing-Ki Shum, Shu-Tao Xia, Fang-Wei Fu, and Yi-Xian Yang, ``On optimal quaternary locally repairable codes,'' in \emph{Proc. IEEE Int. Symp. Inf. Theory (ISIT)}, pp. 3267--3272, 2021.

\bibitem{Ketkar2006Nonbinary}
Avanti Ketkar, Andreas Klappenecker, Santosh Kumar, and Pradeep Kiran Sarvepalli, ``Nonbinary stabilizer codes over finite fields,'' \emph{IEEE Trans. Inf. Theory}, vol. 52, no. 11, pp. 4892--4914, 2006.

\bibitem{Knill1997Theory}
Emanuel Knill and Raymond Laflamme, ``Theory of quantum error-correcting codes,'' \emph{Phys. Rev. A}, vol. 55, no. 2, pp. 900--911, 1997.

\bibitem{Kong2021}
Xiangliang Kong, Xin Wang, and Gennian Ge, ``New constructions of optimal locally repairable codes with super-linear length,'' \emph{IEEE Trans. Inf. Theory}, vol. 67, no. 10, pp. 6491--6506, 2021.

\bibitem{Luo2019}
Yuan Luo, Chaoping Xing, and Chen Yuan, ``Optimal locally repairable codes of distance 3 and 4 via cyclic codes,'' \emph{IEEE Trans. Inf. Theory}, vol. 65, no. 2, pp. 1048--1053, 2019.

\bibitem{MacWilliams1917}
Florence Jessie MacWilliams and Neil James Alexander Sloane, \emph{The Theory of Error-Correcting Codes}. Amsterdam, The Netherlands: North-Holland, 1977.

\bibitem{Prakash2012}
Narayanamoorthy Prakash, Govinda M. Kamath, Lalitha Vadlamani, and Panganamala Vijay Kumar, ``Optimal linear codes with a local-error-correction property,'' in \emph{Proc. IEEE Int. Symp. Inf. Theory (ISIT)}, pp. 2776--2780, 2012.

\bibitem{Rains1999Nonbinary}
Eric Michael Rains, ``Nonbinary quantum codes,'' \emph{IEEE Trans. Inf. Theory}, vol. 45, no. 6, pp. 1827--1832, 1999.

\bibitem{Steane1996Simple}
Andrew Martin Steane, ``Simple quantum error-correcting codes,'' \emph{Phys. Rev. A}, vol. 54, no. 6, pp. 4741--4751, 1996.

\bibitem{Xi2022}
Yuanxiao Xi, Xiangliang Kong, and Gennian Ge, ``Optimal quaternary locally repairable codes attaining the Singleton-like bound,'' \href{https://arxiv.org/abs/2206.05805}{arXiv:2206.05805}, 2022.

\bibitem{Xu2023}
Li Xu, Zhengchun Zhou, Jun Zhang, and Sihem Mesnager, ``Optimal quaternary $(r,\delta)$-locally recoverable codes: Their structures and complete classification,'' \emph{Des. Codes Cryptogr.}, vol. 91, no. 4, pp. 1495--1526, 2023.

\bibitem{ZhouCao2025-Opt}
Kun Zhou and Meng Cao, ``Optimal quantum $(r,\delta)$-locally repairable codes via classical ones,'' \emph{J. Combin. Theory Ser. A}, vol. 223, Art. no. 106212, 2026.

\bibitem{ZM2026}
Kun Zhou and Meng Cao, ``Criterion and construction framework for impure quantum $(r,\delta)$-LRCs from optimal $(r,\delta)$-LRCs,'' \href{https://arxiv.org/abs/2611.27626}{arXiv:2611.27626}, 2026.

\end{thebibliography}
\end{document}